\documentclass[10pt,prd,aps,twocolumn,preprintnumbers,showpacs,nofootinbib,superscriptaddress,notitlepage]{revtex4-2}
\usepackage{amssymb,amsthm,amsmath}
\usepackage{textcomp}
\usepackage{subfig,graphicx}
\usepackage{color}
\usepackage{slashed}
\usepackage{verbatim}
\usepackage[normalem]{ulem}
\usepackage{rotating}
\usepackage{multirow}
\usepackage{booktabs,bm}
\usepackage{etoolbox}
\usepackage[colorlinks,
linkcolor=red,
anchorcolor=blue,
citecolor=blue
]{hyperref}
\allowdisplaybreaks[2]
\newcommand{\sysname}{\textsc{IPQCD}}
\newcommand{\dd}{\mathrm{d}}
\newcommand{\Tr}{\operatorname{Tr}}

\color{black}

\begin{document}

\title[IPQCD]{%
  Intelligent PQCD Copilot: An AI Agent for Exclusive Heavy-Hadron Calculations\\[10pt]
  \includegraphics[width=0.20\textwidth]{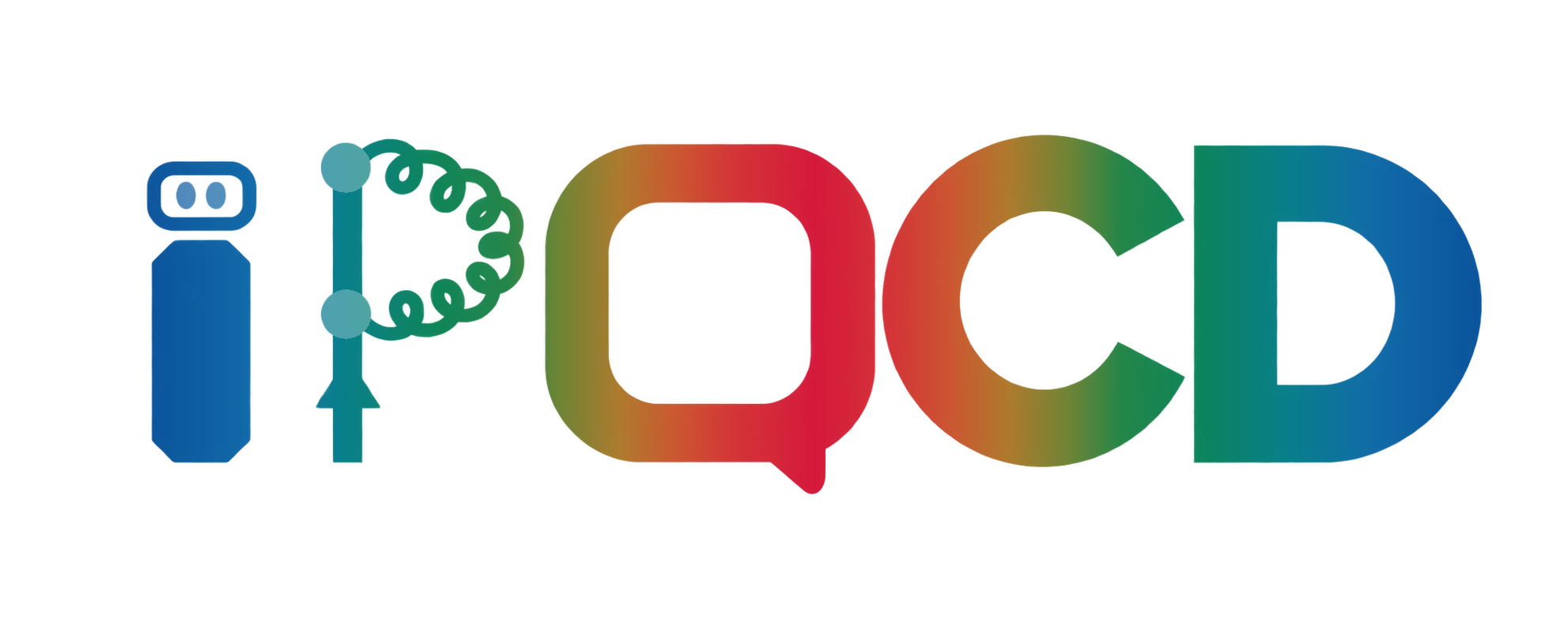}%
}

\author{Ya Li}
\email[Email: ]{liyakelly@163.com}
\affiliation{Department of Physics and Institute of Theoretical Physics,
Nanjing Normal University, Nanjing, Jiangsu 210023, China}
\affiliation{Nanjing Key Laboratory of Particle Physics and Astrophysics,
Nanjing, Jiangsu 210023, China}
\author{Wei Wang}
\email[Email: ]{wei.wang@sjtu.edu.cn}
\affiliation{State Key Laboratory of Dark Matter Physics, Key Laboratory for Particle Astrophysics and Cosmology (MOE),
Shanghai Key Laboratory for Particle Physics and Cosmology, Tsung-Dao Lee Institute and School of Physics and Astronomy,
Shanghai Jiao Tong University, Shanghai 200240, China}
\affiliation{Southern Center for Nuclear-Science Theory (SCNT), Institute of Modern Physics,
Chinese Academy of Sciences, Huizhou 516000, Guangdong Province, China}

\author{Zhi-Peng Xing}
\email[Email: ]{zpxing@nnu.edu.cn(Corresponding author)}
\affiliation{Department of Physics and Institute of Theoretical Physics,
Nanjing Normal University, Nanjing, Jiangsu 210023, China}
\affiliation{Nanjing Key Laboratory of Particle Physics and Astrophysics,
Nanjing, Jiangsu 210023, China}

\author{Chao-Qi Zhang}
\email[Email: ]{cqzhang@nnu.edu.cn}
\affiliation{Department of Physics and Institute of Theoretical Physics,
Nanjing Normal University, Nanjing, Jiangsu 210023, China}
\affiliation{Nanjing Key Laboratory of Particle Physics and Astrophysics,
Nanjing, Jiangsu 210023, China}
\author{Rui-Lin Zhu}
\email[Email: ]{rlzhu@njnu.edu.cn}
\affiliation{Department of Physics and Institute of Theoretical Physics,
Nanjing Normal University, Nanjing, Jiangsu 210023, China}
\affiliation{Nanjing Key Laboratory of Particle Physics and Astrophysics,
Nanjing, Jiangsu 210023, China}

\begin{abstract}
We present Intelligent PQCD Copilot (IPQCD), an AI agent for perturbative QCD calculations of exclusive heavy-hadron processes based on transverse-momentum factorization. The agent formulates and reviews the plan for each calculation, then calls five tools to generate Feynman diagrams, construct and simplify amplitudes, assemble convolution integrals, and evaluate them numerically. After developing IPQCD, we test its accuracy on pseudoscalar \(B\) meson transition form factors and nonleptonic two-body \(B\)-meson decays. The pseudoscalar \(B\) meson transition form factors at \(q^2=0\) and the CP-averaged branching fractions and direct CP asymmetries of four nonleptonic two-body \(B\)-meson decays agree with independent manual calculations within the quoted uncertainties. We also test the ability of IPQCD to calculate a new process by computing seven complex \(P\)-wave two-meson transition form factors for each of the \(\pi\pi\), \(K\pi\), and \(KK\) channels. After completing the IPQCD calculations, we compare the moduli of these form factors with the results of an independent manual calculation and find an agreement at the level of the numerical uncertainties.
\end{abstract}

\maketitle

\noindent{\bf \textit{1. Introduction} }
In recent years, large language models (LLMs) have demonstrated powerful capabilities in production and everyday life. Based on the Transformer architecture~\cite{Vaswani:2017transformer}, they learn patterns in text by predicting the next token and have developed multimodal understanding and complex task-handling capabilities beyond language~\cite{OpenAI:2023ktj,Anthropic:2024claude3,GeminiTeam:2023gemini}. For example, LLM-based systems can identify objects and their spatial relationships in complex images, interpret data by combining charts and text~\cite{Bai:2025qwenVL}, generate short animations with coherent motion~\cite{Kondratyuk:2024videopoet}, and infer possible encoding rules from patterns in ciphertext. These capabilities are driving the use of artificial intelligence in scientific research, and artificial intelligence for science (AI for Science) has become an important direction in current scientific development~\cite{OECD:2023AIScience,Berens:2023AIagenda,Zheng:2025scientificLLM,Wei:2025agenticScience}. In mathematics, AI has demonstrated the ability to handle complex reasoning problems. 
A study reported that an LLM-based formal proof agent solved 9 of 353 open Erd\H{o}s problems and proved 44 of 492 OEIS conjectures~\cite{Tsoukalas:2026proof}. In this year, the number theorist Levent Alp\"oge announced that he had developed a formal Lean proof of the Riemann hypothesis in collaboration with Claude~\cite{Hassanat:2026riemann}. In physics research, LLMs have been used in fusion diagnostics and experimental workflows~\cite{Baud:2026fusion,Ma:2026plasma,Gorse:2025WEST,Baud:2026plasmaaura}, and in astronomical observations and data analysis~\cite{Wang:2025starwhisper,Stoppa:2025transients,Sun:2026mephisto,Estevez:2026alerce,Zhou:2026nusrcagent}.
They have also been used in materials design, synthesis, and fabrication~\cite{Choi:2025materials,Chen:2026perovskite,Song:2025chemagents,Takahara:2026synagent,Bassen:2026synthesis}, quantum information processing and control~\cite{Cao:2026quantum,Zhou:2025quantum,Jern:2025agentq,Zhao:2026qctrl,Sheng:2026tweezers}, experimental optics~\cite{Uddin:2026optics}, computational fluid dynamics~\cite{Yue:2026foamagent}, etc.
In particle physics, LLM-based agents have been used for data analysis and workflow development related to experiments such as CMS, ATLAS, and BESIII~\cite{Moreno:2026hep,Costa:2026agentrivet,He:2026drsai}. They have also begun to be used in lattice QCD~\cite{Gao:2026cpd}, perturbative QCD calculations~\cite{Kang:2026trt}, and symmetry  analysis~\cite{Zhang:2026ucp,Geng:2026fpy}.
Phenomaton uses AI agents to organize particle phenomenology calculations~\cite{Menzo:2026phenomaton}, and AutoPhysicist-T links claims in theoretical physics manuscripts to the derivations and computations that support them~\cite{Chen:2026autophysicist}.

In particle physics, particularly in heavy-flavor physics, accurate and reliable calculations of exclusive heavy-hadron decays are crucial for interpreting experimental measurements and testing the Standard Model (SM)~\cite{HFLAV:2024ctg,PDG:2024cfk}. Especially for precision testing of SM  and searches for new physics. 
In theoretical calculations, the PQCD method based on transverse-momentum factorization is one of the reliable methods for calculating exclusive heavy-hadron decays~\cite{Li:1992nu,Li:1994iu,Kurimoto:2001zj,Lu:2000em,Ali:2007ff}. In this approach, the decay amplitude is written as a convolution of short-distance hard-scattering kernels with hadronic light-cone distribution amplitudes (LCDAs)~\cite{Hua:2020usv,Hua:2020gnw,Yan:2025ocu}. The transverse momenta of the partons are retained, and Sudakov resummation suppresses contributions from large transverse separations~\cite{Li:1994iu,Li:1994cka,Li:2001ay}.  However, current PQCD calculations are technically complex and computationally demanding. In the large-recoil limit, one needs to establish the light-cone kinematics of the initial- and final-state hadrons and their constituent partons, and derive the short-distance hard-scattering kernel from QCD interactions using consistent momentum assignments and approximations~\cite{Zhang:2026fourbody,Zhang:2026rqa,Rui:2021fourbody,Wu:2025fourbody}. Reliable theoretical predictions often also require evaluating the effects of higher-order QCD corrections~\cite{Cheng:2014nlo,Li:2012nlo}. Second, an exclusive decay process often involves many Feynman diagrams~\cite{Lu:2009baryon,Rui:2024baryon}, and their number grows rapidly as the order of the $\alpha_s$ expansion increases. Even at a fixed perturbative order, including higher-twist components of the light-cone distribution amplitudes of the initial- and final-state hadrons introduces more projector structures and convolution terms. This increases the analytic and numerical workload, slowing efforts to improve the precision of PQCD predictions and extend calculations to more decay channels.

The emergence of AI has made it possible to carry out dynamical analyses and complex calculations on behalf of researchers. For this purpose, we developed the Intelligent PQCD Copilot (\sysname\ ) agent, which provides a platform for researchers and AI to collaborate on PQCD research. Based on the basic principles and derivation methods of PQCD calculations, we integrated specialized skills and computational tools into the agent framework, defining the boundaries and division of work between autonomous AI planning and tool execution.The skills define the physical constraints and derivation rules. AI uses them to formulate a calculation plan and call the corresponding tools. Within this framework, \sysname\ follows the general scientific-computing workflow and outputs intermediate products and final results for researchers to check and reproduce.

\noindent{\bf \textit{2. Theoretical framework} }
The PQCD approach uses transverse-momentum-dependent factorization to separate short-distance scattering from the hadronic distributions~\cite{Li:1992nu,Li:1994iu,Kurimoto:2001zj,Lu:2000em,Ali:2007ff}. The parton longitudinal momentum fractions and transverse momenta are retained in the convolution. After Fourier transformation in the transverse momenta, the matrix element at a given perturbative order and twist can be written schematically as
\begin{align}
 \mathcal M &= \sum_g\int[\dd x]_g[\dd b]_g\,\mathcal C_g(t_g)
 \Tr\!\left[H_g(\{x\},\{b\};t_g)\prod_h\Phi_h\right]\notag\\
 &\qquad\times J_g(\{x\})\,\exp[-S_g(\{x\},\{b\};t_g)] .
 \label{eq:factorization}
\end{align}
Here $g$ labels the Feynman diagram and its operator and flavor assignment. $H_g$ is the short-distance hard kernel, $\Phi_h$ denotes the light-cone distribution amplitude (LCDA) of an initial- or final-state hadron, and $\mathcal C_g$ denotes the short-distance coefficients. The variables $x$ are the parton longitudinal momentum fractions and the variables $b$ are conjugate to the transverse momenta $k_T$. The factors $\exp[-S_g]$ and $J_g$ arise from $k_T$ and threshold resummation, respectively.

We write a four-momentum as $p=(p^+,p^-,\bm p_T)$, with $p^\pm=(p^0\pm p^3)/\sqrt{2}$. As an example, consider a $B\to P$ transition in the $B$ rest frame, where $P$ is a light pseudoscalar meson moving in the minus direction. With $q=p_B-p$ and $M=m_B$, the energy of the recoiling meson is $E_P=(M^2+m_P^2-q^2)/(2M)$. At small $q^2$ and $m_P^2\ll M^2$, the meson has large recoil. Neglecting $m_P^2/M^2$ in the hard kinematics gives the light-cone momentum assignment~\cite{Kurimoto:2001zj,Cheng:2014nlo}
\begin{eqnarray}
&& p_B = \frac{M}{\sqrt{2}}(1,1,\bm 0_T),\;
 p = \frac{M}{\sqrt{2}}(0,\eta,\bm 0_T),\;
 \eta = 1-\frac{q^2}{M^2},\notag\\
&& k_B = (x_B p_B^+,0,\bm k_{BT}),\;\;
 k_P = (0,x_Pp^-,\bm k_{PT}),
 \label{eq:pqcd-recoil}
\end{eqnarray}

where $k_B$ and $k_P$ are the spectator parton momenta in the two mesons. This approximation drops the small light-cone components in the hard scattering and retains the parton transverse momenta in the propagators. The longitudinal fractions and transverse momenta enter the internal propagator virtualities. Their assignments depend on the diagram and the specified LCDA.

Radiative corrections to the meson wave functions generate large double logarithms in the transverse momentum. The $k_T$ resummation of these logarithms gives the Sudakov factor $\exp(-S_g)$, which suppresses the region of large transverse separation $b$~\cite{Li:1992nu,Li:1994iu,Kurimoto:2001zj}. The Sudakov exponent also includes the quark evolution between the factorization scale $1/b$ and the hard scale $t_g$.

When a longitudinal momentum fraction approaches an endpoint, an internal quark can go nearly on shell. The resulting double logarithms of the longitudinal momentum fraction are summed by threshold resummation into a jet function~\cite{Li:2001ay,Cheng:2014nlo}. In the terms to which this resummation is applied, a commonly used parametrization of the jet function is
 $S_t(\xi;c)=\frac{2^{1+2c}\Gamma(3/2+c)}{\sqrt{\pi}\,\Gamma(1+c)}[\xi(1-\xi)]^c$, $\int_0^1\dd\xi\,S_t(\xi;c)=1$.
The argument $\xi$ is the longitudinal fraction associated with the endpoint of the corresponding propagator.

The hard scale is chosen for each diagram from the virtualities of the internal propagators and the inverse transverse separations. For a diagram with two relevant propagator virtualities $\alpha_g$ and $\beta_g$, a usual choice is~\cite{Kurimoto:2001zj,Ali:2007ff}
 $t_g=\max\!\left(\sqrt{|\alpha_g|},\sqrt{|\beta_g|},\{1/b_i\}_g\right)$.
The running coupling $\alpha_s$ and, for the weak Hamiltonian, the Wilson coefficients are evaluated at this scale. The virtualities and transverse separations vary over the integration domain, so $t_g$ is evaluated at each integration point.

In practical applications and calculations, PQCD has a high computational workload and complexity. For example, calculating the next-to-leading-order (NLO) correction to the $B\to\pi$ form factors requires considering more Feynman diagrams, the three-particle wave functions of the $B$ meson and pion, and higher-order corrections to the hard kernel, while carefully handling the cancellation of infrared divergences~\cite{Cheng:2014nlo}. 
Even a leading-order (LO) calculation can be technically challenging. 
In a recent PQCD calculation of four-body semileptonic $B$ decays~\cite{Zhang:2026fourbody}, the decay distribution depends on the meson-pair invariant mass squared $s=(p_1+p_2)^2$, the lepton-pair invariant mass squared $q^2$, and three angular variables. The calculation requires not only determining the magnitude of the matrix element, but also integrating over the full phase space to obtain the complete decay result. PQCD calculations of heavy-baryon decays can be even more difficult. For example, the LO calculation of $\Lambda_b\to p\pi^-$ requires two hard-gluon exchanges connecting to the two light spectator quarks in the $\Lambda_b$~\cite{Lu:2009baryon}. This process involves about 200 Feynman diagrams. After a twist expansion, the number of amplitudes at specified twists to be calculated reaches the thousands. Thus, the high complexity and large computational workload of PQCD calculations have become obstacles to further studies using this method.

\noindent{\bf \textit{3. Agent-assisted calculation workflow} }
The PQCD calculation procedure can start from the matrix element. First, the quark model is used to determine the quark flavor composition of the initial- and final-state hadrons. The effective weak Hamiltonian is then selected according to the quark flavor transition in the process, and the decay matrix element is constructed. Then the momenta of the constituent quarks in the initial- and final-state hadrons are constructed. In the large-recoil limit, the momenta of the initial- and final-state light quarks are mainly along the light-cone direction, while their transverse momenta $k_T$ are retained. Finally, at the chosen $\alpha_s$ order, the contributing Feynman diagrams are drawn and the amplitude for each diagram is constructed using the Feynman rules.

Next, the amplitudes are simplified and calculated. Previous studies have shown that $k_T$ is important in the small-$x$ region~\cite{Li:1992nu,Li:1994iu,Kurimoto:2001zj}. Therefore, in the subsequent simplification, $k_T$ can be neglected in the numerators but retained in the denominators, where endpoint contributions are large. The propagator denominators containing $k_T$ are then Fourier transformed to obtain the integral kernels in $b$ space. The Sudakov factor and jet function resum transverse-momentum and threshold logarithms, suppressing large-\(b\) and small-\(x\) contributions, respectively. Finally, the convolution expressions derived above are numerically integrated.

In \sysname, AI plans the kinematics and executes the PQCD steps by calling five tools in sequence. The skills define the calculation rules, while fixed physical inputs are organized in dedicated libraries. The LCDA library provides the hadron projectors, distribution amplitudes, and parameters at the selected twists. The Hamiltonian library provides the operator basis, CKM factors, and Wilson coefficients. The Feynman-rules library provides the expressions for vertices, propagators, and current insertions.

The planning model AI A formulates a calculation plan from the researcher's request. The plan specifies the decay process, matrix element, quark flavor composition of the initial- and final-state hadrons, effective weak Hamiltonian, momentum of each quark, etc. After AI A completes the plan, AI B reviews it. AI A and AI B share the same skill library but have different prompts. AI B checks the plan in a separate context, including the flavor, momentum conservation, and the definitions and normalization of the requested quantities. If the review identifies a problem, AI A revises the plan. Once the plan passes AI B's review, \sysname\ calls the computational tools in sequence to perform the calculation in a fixed workflow. The tool workflow is
\begin{align}
 \texttt{X-diagram}&\longrightarrow\texttt{X-amplitude}
 \longrightarrow\texttt{X-simplify}\notag\\
 &\longrightarrow\texttt{X-resummation}
 \longrightarrow\texttt{X-numerical}.
 \label{eq:five-stages}
\end{align}

\texttt{X-diagram} enumerates Feynman diagrams using the PQCD prescription and the flavor content of the initial and final states. For each spectator quark that does not participate in the weak decay, it includes a hard-gluon connection that transfers momentum to the quark, changing its initial soft momentum into the collinear momentum required in the final-state hadron. The tool writes the diagrams in the standard CXZ format defined for \sysname\ and generates a PDF diagram collection for visual inspection.
\texttt{X-amplitude} applies the Feynman rules to the vertices and propagators in each diagram and inserts the LCDAs at the selected twists to construct the amplitude of each diagram with its Dirac, Lorentz, and color indices. After constructing the amplitudes, the tool automatically generates the LaTeX file \texttt{amplitudes.note.tex}, which researchers can compile into a PDF for inspection.
\texttt{X-simplify} simplifies the Dirac structure of the amplitudes. To reduce the time required for simplification, we represent the Dirac matrices in the Dirac representation and use helicity projections for the polarization vectors and spinors. The Dirac algebra can then be simplified through direct matrix multiplication, increasing the simplification speed. The tool also writes the simplified expressions to \texttt{amplitudes.simplified.note.tex} for inspection.
\texttt{X-resummation} assembles the Fourier-transformed kernels with the Sudakov factor and the jet function into convolution expressions. The tool writes the resulting factorization formulas to \texttt{sudakov.note.tex} for inspection.
\texttt{X-numerical} generates C++ code for the convolution integrals, compiles the code, and performs numerical integration using GSL. The generated C++ program follows the standard layout we define for \sysname, so researchers can read and inspect the source code.

\begin{figure*}[t]
    \centering
    \includegraphics[width=\textwidth]{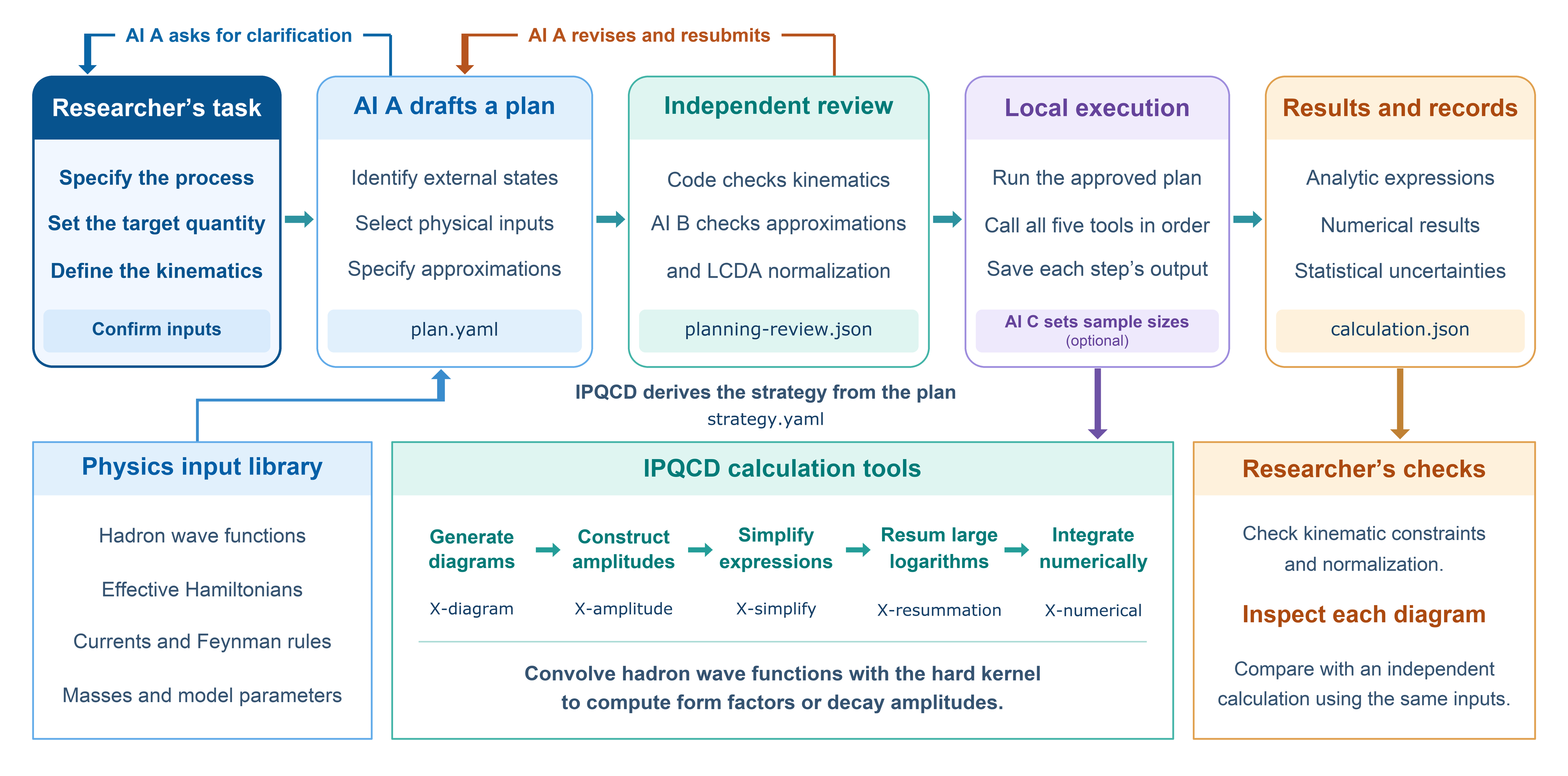}
    \caption{Architecture and calculation workflow of \sysname,
    illustrating the planning and review of the physical inputs,
    the execution of the five PQCD computational tools, and the
    verification of the calculation results.}
    \label{fig:workflow}
\end{figure*}

AI C receives the preliminary integration results, determines the number of sampling points according to the numerical accuracy requested by the user, and performs the production integration. The numerical integration gives the real and imaginary parts and their sampling errors. The agent saves the physical inputs, Feynman diagrams, intermediate expressions, numerical code, and final results for researchers to check and reproduce the calculation. Figure~\ref{fig:workflow} shows this workflow.

\noindent{\bf \textit{4. \sysname\ test calculations} }
After the design of \sysname\ was completed, we first used it to attempt calculations of processes that had already been completed independently in the PQCD approach. We selected two complementary test cases: pseudoscalar \(B\) meson transition form factors and nonleptonic two-body decays. The first tests whether \sysname\ can calculate an operator matrix element and extract form factors from it; the second tests whether, for a complete process, \sysname\ can start from the matrix element and carry the calculation through to predictions for the final physical observables. Below we first define the comparison processes and manual calculations, and then report the results obtained with \sysname.

\noindent{\bf \textit{4.1. Definitions of comparison processes and manual calculations} }
We use the hadronic definitions and factorization formulas of previous PQCD work rather than repeating them. The heavy-to-light form factors follow the conventions of Refs.~\cite{Kurimoto:2001zj,Zhang:2024rmb}, and the nonleptonic calculation follows the operator basis, topologies and phase conventions of the PQCD global analysis of Ref.~\cite{Hua:2020usv}.

For the pseudoscalar \(B\) meson transition form factors, we calculate \(F_+\), \(F_0\) and \(F_T\) at \(q^2=0\) for \(B^-\to K^-\), \(B^-\to\pi^-\), and the \(\eta_q\) components of \(B^-\to\eta\) and \(B^-\to\eta'\). The calculation includes the two leading single-hard-gluon attachments and takes as inputs the \(B\)-meson LCDA and the twist-2 and twist-3 light-pseudoscalar LCDAs. We set the masses, decay constants and LCDA models to be consistent with the reference.

For the nonleptonic test, we select the following processes to calculate and compare the CP-averaged branching fractions and direct CP asymmetries: \(B^0\to\bar K^0\pi^0\), \(B^0\to\pi^-\pi^+\), \(B^-\to\bar K^0\pi^-\), and \(B^-\to\pi^0K^-\). The calculation includes leading-order (LO) amplitudes and likewise uses the \(B\)-meson LCDA and the twist-2 and twist-3 LCDAs of the light pseudoscalars as inputs. The masses, decay constants, and LCDA models are set consistently with the reference calculation.

\noindent{\bf \textit{4.2. \sysname\ results and comparison} }
For a specified process and set of inputs, \sysname\ follows the five-stage workflow described above: it generates the diagrams required for the chosen twist, constructs the amplitude of each diagram, performs the Dirac and color contractions, and assembles the Fourier-transformed kernels with the Sudakov and threshold factors. It then generates and compiles a C++ program and evaluates the convolution integrals numerically with GSL. The reference factorization formulas and numerical programs used for comparison are not provided to \sysname\ ; they are used only after the calculation is complete.

We first compare the pseudoscalar \(B\) meson transition form factors for the four channels analytically with the reference factorization formulas and find complete agreement. Subsequently, IPQCD performs the integrations according to the strategy set by the AI and compares the numerical results with independent runs of the corresponding manual programs (Table~\ref{tab:ipqcd-single}).
\begin{table}[t]
\caption{Pseudoscalar \(B\) meson transition form factors at \(q^2=0\). All coefficients are dimensionless, and quoted uncertainties are numerical integration statistics only. The \(K\), \(\pi\), \(\eta\) and \(\eta'\) entries have recorded agent and manual errors. The \(\eta^{(\prime)}\) rows use the corresponding \(\eta_q\) flavor components and template mixing weights. All quoted uncertainties are numerical integration statistics only.}\label{tab:ipqcd-single}
\centering
\small
\begin{tabular}{@{}llrr@{}}
\toprule
Channels & Values & \sysname\qquad\qquad & Manual program \\
\midrule
\(B^-\to K^-\) & \(F_+\) & \(0.342109\pm0.000201\) & \(0.341903\pm0.000115\) \\
 & \(F_0\) & \(0.342109\pm0.000201\) & \(0.341903\pm0.000115\) \\
 & \(F_T\) & \(0.354300\pm0.000202\) & \(0.354095\pm0.000118\) \\
\addlinespace
\(B^-\to\pi^-\) & \(F_+\) & \(0.276851\pm0.000195\) & \(0.276832\pm0.000100\) \\
 & \(F_0\) & \(0.276851\pm0.000195\) & \(0.276832\pm0.000100\) \\
 & \(F_T\) & \(0.231039\pm0.000151\) & \(0.231008\pm0.000080\) \\
\addlinespace
\(B^-\to\eta\) & \(F_+\) & \(0.141525\pm0.000046\) & \(0.141446\pm0.000048\) \\
 & \(F_0\) & \(0.141525\pm0.000046\) & \(0.141446\pm0.000048\) \\
 & \(F_T\) & \(0.147474\pm0.000047\) & \(0.147406\pm0.000050\) \\
\addlinespace
\(B^-\to\eta'\) & \(F_+\) & \(0.115830\pm0.000037\) & \(0.115772\pm0.000040\) \\
 & \(F_0\) & \(0.115830\pm0.000037\) & \(0.115772\pm0.000040\) \\
 & \(F_T\) & \(0.129177\pm0.000040\) & \(0.129138\pm0.000044\) \\
\bottomrule
\end{tabular}
\end{table}
The numerical results from \sysname\ agree fully, within the integration errors, with those obtained from the reference computer programs.

For the nonleptonic modes, the momentum-fraction conventions of IPQCD and the manual program are opposite. After the coordinate transformation \(x\to1-x\), the analytic amplitude generated by IPQCD agrees exactly with the manual calculation. Table~\ref{tab:ipqcd-nonleptonic} compares the results from IPQCD and the manual program.
\begin{table}[t]
\caption{Comparison for four nonleptonic two-body \(B\) decays. The CP-averaged branching fraction \(\overline{\mathrm{Br}}\) is given in units of \(10^{-6}\), and the direct CP asymmetry \(A_{\rm CP}^{\rm dir}\) is given in percent. All quoted uncertainties are numerical integration statistics only.}\label{tab:ipqcd-nonleptonic}
\centering
\scriptsize
\setlength{\tabcolsep}{3pt}
\begin{tabular}{@{}llrr@{}}
\toprule
Process & Observable & \sysname & Manual \\
\midrule
\(B^0\to\bar K^0\pi^0\) & \(\overline{\mathrm{Br}}\) & \(9.054\pm0.125\) & \(9.048\pm0.014\) \\
 & \(A_{\rm CP}^{\rm dir}\) & \((-4.19\pm1.38)\%\) & \((-4.07\pm0.04)\%\) \\
\midrule
\(B^0\to\pi^-\pi^+\) & \(\overline{\mathrm{Br}}\) & \(5.581\pm0.058\) & \(5.539\pm0.036\) \\
 & \(A_{\rm CP}^{\rm dir}\) & \((+22.12\pm1.00)\%\) & \((+22.13\pm0.02)\%\) \\
\midrule
\(B^-\to\bar K^0\pi^-\) & \(\overline{\mathrm{Br}}\) & \(23.514\pm0.290\) & \(23.427\pm0.019\) \\
 & \(A_{\rm CP}^{\rm dir}\) & \((-2.51\pm1.23)\%\) & \((-2.79\pm0.02)\%\) \\
\midrule
\(B^-\to\pi^0K^-\) & \(\overline{\mathrm{Br}}\) & \(13.314\pm0.155\) & \(13.205\pm0.011\) \\
 & \(A_{\rm CP}^{\rm dir}\) & \((-5.67\pm1.17)\%\) & \((-6.05\pm0.05)\%\) \\
\bottomrule
\end{tabular}
\end{table}
After numerical integration, the results from IPQCD agree completely with the manual calculation within the quoted errors.

\noindent{\bf \textit{5. \sysname\ exploration of a new-process calculation} }
Having validated the workflow against existing calculations, we now use \sysname\ to explore a process for which no reference result is supplied. We choose the \(P\)-wave two-meson transition form factors in current-induced \(B\to P_1P_2\) transitions. An independent manual calculation of the same process was carried out while \sysname\ was being developed~\cite{Zhang:2026rqa}. At the time of the \sysname\ calculation, this work had not yet been posted to arXiv: the agent received no information about the work in progress, and the work could not be found online.

\noindent{\bf \textit{5.1. $P$-wave two-meson transition form factors} }
Two-meson transition form factors describe the hadronic part of a current-induced multibody decay,
\(\langle P_1(p_1)P_2(p_2)|\bar q_f\Gamma b|B(p_B)\rangle\).
We define \(p=p_1+p_2\), \(q=p_B-p\), \(s=p^2\), and \(Q=q^2\). The invariant \(s\) is the pair mass squared, and \(Q\) is the momentum transfer carried by the current. This matrix element contains the hadronic current alone; it is distinct from a vacuum-to-pair matrix element and from the two-body nonleptonic amplitude \(B\to P_2P_3\), which has a different operator and external-state content. Charge-conjugate definitions are used for an anti-\(b\) initial meson.

We adopt the \(P\)-wave basis and conventions used in the independent manual calculation of Ref.~\cite{Zhang:2026rqa}. The invariant \(s\), the momentum transfer \(Q\), the momentum-sharing variable \(\zeta\), and the angle \(\theta\) in the pair rest frame together determine the kinematics. The phase-space region and the large-recoil limit are consistent with Ref.~\cite{Zhang:2026rqa}.

The decomposition in the cited work contains four vector or axial-vector coefficients and three contracted tensor or pseudotensor coefficients: \(F_\perp\), \(F_\parallel\), \(F_t\), \(F_0\), \(F_\perp^T\), \(F_\parallel^T\) and \(F_0^T\). These coefficients are obtained from an orthogonal covariant basis using the projection, phase and angular conventions of Ref.~\cite{Zhang:2026rqa}.

\noindent{\bf \textit{5.2. Independent calculation with \sysname} }
With the process defined, the \sysname\ calculation was carried out without any material from the independent manual calculation. It followed the same five-stage workflow: generation of the diagrams, amplitude construction, Dirac and color contraction, convolution assembly, and numerical evaluation. The agent received only the process specification, the standard PQCD rules and the physical inputs.

We evaluate the channels $B^0\to(\pi^+\pi^-)_P$, $B^0\to(K^+\pi^-)_P$ and $B_s^0\to(K^+K^-)_P$ at $Q=0$. Their definitions use $B^0=(d\bar b)$ and $B_s^0=(s\bar b)$ with the corresponding anti-$b$ currents. The pair masses are $\omega=0.77526$, $0.89555$ and $1.01946\,\mathrm{GeV}$, respectively. Each channel has a longitudinal and a transverse run.

Table~\ref{tab:ipqcd-pair} compares the seven coefficient moduli obtained by \sysname\ with those from the independent manual calculation of Ref.~\cite{Zhang:2026rqa}. Taking the modulus of each computed complex coefficient and rounding to two decimal places reproduces all 21 entries of that comparison.

\begin{table*}[t]
\caption{Moduli of the $P$-wave two-meson form factors at $q^2=0$ and $\omega_1=m_R$ for three decay channels, calculated using \sysname\ and the independent manual calculation~\cite{Zhang:2026rqa}. Here, $m_R$ denotes the mass of the corresponding resonance, with $m_R=0.77526$, $0.89555$, and $1.01946\,\mathrm{GeV}$ for the $\pi\pi$, $K\pi$, and $KK$ channels, respectively. All quoted uncertainties are numerical integration statistics only.}
\label{tab:ipqcd-pair}
\centering
\small
\setlength{\tabcolsep}{4pt}
\begin{tabular}{@{}lrrrrrr@{}}
\toprule
& \multicolumn{2}{c}{$\pi\pi$}
& \multicolumn{2}{c}{$K\pi$}
& \multicolumn{2}{c}{$KK$} \\
\cmidrule(lr){2-3}\cmidrule(lr){4-5}\cmidrule(l){6-7}
Coefficient
& \multicolumn{1}{c}{IPQCD}
& \multicolumn{1}{c}{Manual}
& \multicolumn{1}{c}{IPQCD}
& \multicolumn{1}{c}{Manual}
& \multicolumn{1}{c}{IPQCD}
& \multicolumn{1}{c}{Manual} \\
\midrule
$|F_\perp|$ & $27.364 \pm 0.010$ & $27.354 \pm 0.002$ & $113.542 \pm 0.036$ & $113.516 \pm 0.004$ & $904.578 \pm 0.317$ & $904.399 \pm 0.031$ \\
$|F_\parallel|$ & $22.965 \pm 0.009$ & $22.957 \pm 0.001$ & $113.629 \pm 0.035$ & $113.598 \pm 0.004$ & $905.655 \pm 0.310$ & $905.561 \pm 0.031$ \\
$|F_0'|$ & $236.214 \pm 0.098$ & $236.145 \pm 0.016$ & $644.361 \pm 0.298$ & $644.562 \pm 0.064$ & $1968.848 \pm 0.917$ & $1968.744 \pm 0.216$ \\
$|F_t'|$ & $236.214 \pm 0.098$ & $236.145 \pm 0.016$ & $644.361 \pm 0.298$ & $644.562 \pm 0.064$ & $1968.848 \pm 0.917$ & $1968.744 \pm 0.216$ \\
$|F_\perp^T|$ & $134.270 \pm 0.050$ & $134.219 \pm 0.008$ & $603.104 \pm 0.187$ & $602.944 \pm 0.020$ & $4778.678 \pm 1.678$ & $4778.632 \pm 0.163$ \\
$|F_\parallel^T|$ & $134.270 \pm 0.050$ & $134.219 \pm 0.008$ & $603.104 \pm 0.187$ & $602.944 \pm 0.020$ & $4778.678 \pm 1.678$ & $4778.632 \pm 0.163$ \\
$|F_0^{T\prime}|$ & $30.339 \pm 0.015$ & $30.344 \pm 0.003$ & $116.901 \pm 0.052$ & $116.937 \pm 0.011$ & $363.456 \pm 0.161$ & $363.399 \pm 0.040$ \\
\bottomrule
\end{tabular}
\end{table*}

We first compare the analytic results with the factorization formulas of Ref.~\cite{Zhang:2026rqa}. The four vector or axial-vector coefficients and three contracted tensor or pseudotensor coefficients obtained by \sysname\ agree with those formulas.

We then compare the numerical results with the independent manual calculation. The six runs cover the longitudinal and transverse contributions in three channels. The moduli of all seven form factors in each channel agree with the manual results to within about one combined numerical integration uncertainty. These results show that the AI in \sysname\ can autonomously plan the calculation of a new process and obtain the full set of form factors even when no reference calculation is available online.

For the comparisons above, we reran the author-provided programs using the same inputs as \sysname. The recalculated results may differ from the published values, mainly because of differences in input parameters. The Supplemental Material provides the numerical results and human-readable intermediate analytic expressions from the \sysname\ runs used in the comparisons in Sections 4 and 5.

\noindent{\bf \textit{6. Discussion and outlook} }
We have developed \sysname\ to carry out PQCD calculations of exclusive
heavy-hadron processes, from a specified matrix element through numerical
evaluation. The agent formulates and reviews the calculation plan, and
five tools perform the analytic and numerical steps using the selected
physical inputs. The saved diagrams, intermediate expressions, and
numerical programs allow researchers to check and reproduce individual
steps of the calculation.

We tested \sysname\ on pseudoscalar \(B\)-meson transition form factors
at \(q^2=0\) and on four nonleptonic two-body \(B\)-meson decays. For the
transition form factors, the analytic results agree with the reference
factorization formulas, and the numerical results agree with those from
independent manual integrations within the integration uncertainties.
For all four nonleptonic channels, the results from \sysname\ agree with
those from the corrected manual calculation program within uncertainties.

We then used \sysname\ to calculate \(P\)-wave two-meson transition form
factors using the process specification, standard PQCD rules, and
physical inputs. For each of the \(\pi\pi\), \(K\pi\), and \(KK\) channels,
\sysname\ obtained seven complex coefficients at \(Q=0\). After the
\sysname\ calculation was complete, we compared the results with those
from an independent manual calculation. Across the 21 coefficient moduli,
the largest relative difference from the manual values was \(0.038\%\).
The complex results also reveal a relative sign between the transverse
tensor coefficients that must be accounted for when matching the phase
conventions.

We plan to extend the calculations to additional decay channels and
incorporate higher-order hard kernels. For the two-meson transitions,
matching the absolute normalization and phase conventions would enable
comparisons of the form factors as functions of the two-meson invariant
mass and momentum transfer. In these comparisons, we would assess
uncertainties from the hadronic inputs and scale variation alongside
numerical integration errors. The resulting form factors could then be
used to study decay spectra and interference-sensitive angular observables.

\noindent{\bf \textit{Declaration of AI use} }
AI assistance was used to organize calculations, inspect computational records and prepare this manuscript. The local standalone Agent used for the calculations is based on the DeepSeek-V4.1-Flash LLM. The numerical results are attributed to runs of this Agent, following the authors’ confirmation. The implementation supports configurable planning and review models; the review role defaults to the planning model unless separately configured. Exact model releases and inference settings should be recorded for production datasets; no unrecorded model version is assigned to archived results. The authors remain responsible for the physical definitions, verification and interpretation of the results.

\noindent{\bf \textit{Code and data availability} }
The source code for  \sysname\ is publicly available at https://github.com/ChaoQ7/IPQCD-1.1.5. The version accompanying this article is v1.1.5. 

\noindent{\bf \textit{Acknowledgements} }
We thank Jin-Xin Tan for helping us design the logo. 
This work is supported by National Natural Science Foundation of China under Grant Nos. 12675119, 12675120, 12322503, 12375088, 12335003, and 12405113. Chao-Qi Zhang is supported by Postgraduate Research \& Practice Innovation Program of Jiangsu Province No. KYCX25\_1937.

\end{document}